\documentclass[pdflatex, sn-mathphys-num,iicol]{sn-jnl}

\usepackage{graphicx}%
\usepackage{multirow}%
\usepackage{amsmath,amssymb,amsfonts}%
\usepackage{amsthm}%
\usepackage{mathrsfs}%
\usepackage[title]{appendix}%
\usepackage{xcolor}%
\usepackage{textcomp}%
\usepackage{manyfoot}%
\usepackage{booktabs}%
\usepackage{algorithm}%
\usepackage{algorithmicx}%
\usepackage{algpseudocode}%
\usepackage{listings}%
\usepackage{mathtools}%
\usepackage{hyperref}

\theoremstyle{thmstyleone}%
\theoremstyle{thmstyletwo}%

\theoremstyle{thmstylethree}%

\begin{document}

\title[Experimental Framework for Characterizing Magneto-mechanical Coupling in Magnetorheological Elastomers]{Experimental Framework for Characterizing Magneto-mechanical Coupling in Magnetorheological Elastomers}


\author[1,2]{\fnm{Paul M.} \sur{Mitalski}} 
\author[3]{\fnm{Aiken L.} \sur{Komensen}} 
\author[1]{\fnm{Dimitar K.} \sur{Vasilev}} 
\author[3,4]{\fnm{Jacob C.} \sur{McGough}} 
\author[3,5]{\fnm{Guang} \sur{Lin}} 
\author[1,6]{\fnm{John A.} \sur{Howarter}} 
\author[5,7]{\fnm{John H.} \sur{Cushman}} 
\author*[1,8,9]{\fnm{Chelsea S.} \sur{Davis}} \email{ChelseaD@udel.edu} 

\affil[1]{\orgname{School of Materials Engineering, Purdue University}, \orgaddress{\city{West Lafayette}, \state{IN}, \postcode{47906}, \country{USA}}} 

\affil[2]{\orgname{Conatus LLC}, \orgaddress{\city{West Lafayette}, \state{IN}, \postcode{47906}, \country{USA}}} 

\affil[3]{\orgname{School of Mechanical Engineering, Purdue University}, \orgaddress{\city{West Lafayette}, \state{IN}, \postcode{47906}, \country{USA}}} 

\affil[4]{\orgname{Aperture LLC}, \orgaddress{\city{Dallas}, \state{TX}, \postcode{75206}, \country{USA}}} 

\affil[5]{\orgname{Department of Mathematics, Purdue University}, \orgaddress{\city{West Lafayette}, \state{IN}, \postcode{47906}, \country{USA}}} 

\affil[6]{\orgname{School of Sustainability Engineering and Environmental Engineering, Purdue University}, \orgaddress{\city{West Lafayette}, \state{IN}, \postcode{47906}, \country{USA}}} 

\affil[7]{\orgname{School of Earth, Atmospheric and Planetary
Sciences, Purdue University}, \orgaddress{\city{West Lafayette}, \state{IN}, \postcode{47906}, \country{USA}}} 

\affil*[8]{\orgname{Department of Materials Science and Engineering, University of Delaware}, \orgaddress{\city{Newark}, \state{DE}, \postcode{19716}, \country{USA}}} 

\affil*[9]{\orgname{Department of Mechanical Engineering, University of Delaware}, \orgaddress{\city{Newark}, \state{DE}, \postcode{19716}, \country{USA}}}


\abstract{Many experimental approaches often treat magnetorheological elastomers (MREs) as conventional elastomeric materials, overlooking the sensitivity of their response to subtle variations in the application of the external magnetic field. We demonstrate such variations can significantly influence the measured behavior, highlighting the need for methodologies that provide insight into MRE magneto-mechanical coupling. This method offers a practical pathway toward generating more representative datasets, enabling improved model development and advancing the reliable integration of MREs into engineering applications. Embracing such experimental rigor has the potential to accelerate the development of models and simulations, ultimately enabling more effective design, manufacturing, and real-world deployment of MRE-based technologies.

MREs exhibit magneto-mechanical behavior that complicates characterization and limits the usability of many existing material models. This work presents a practical and accessible experimental methodology for uniaxial compression testing of MRE specimens using a modified universal testing system (UTS) equipped with tunable magnetic platen assemblies. The method enables controlled variation of magnet spacing and specimen position under identical mechanical loading conditions. This method allows multiple magneto-mechanical loading scenarios to be explored without specialized hardware. Ancillary measurements are used to characterize the externally applied magnetic field and to quantify magnet-to-magnet pull-forces, enabling separation of system-induced magnetic effects from the material response. A post-processing strategy is introduced that reconstructs constant field material behavior from a sequence of standard compression tests. The methodology provides an adaptable platform for generating datasets needed to improve parameter identification, validate models, and support simulation of MREs in realistic environments.}




\maketitle

\section{Introduction}\label{sec:Introduction}


Magnetorheological elastomers (MREs) represent a subclass of magnetorheological (MR) materials that typically consist of a rubber-like solid matrix with dispersed ferromagnetic particles. MREs are classified as smart or active materials due to their predictable and controllable response to an externally applied magnetic field \cite{Kang2020, Bastola2020, Liu2019, Bahl2020}. In recent years, there has been substantial growth in the characterization and investigation of MREs driven by applications such as responsive soft robotic end effectors, adaptive mounts, haptic touch-responsive panels, and pneumatic actuators \cite{Pagoli2024, Hoang2009, Wang2009Sensing, Wang2023Valve}. A primary goal of MRE research is to mathematically describe the complex cause-and-effect relationships between experimental inputs and material response.  Combining the development of mathematical models with new experimental approaches will ultimately drive innovation and deployment of MREs across research and industry.

Uniaxial compression testing of cylindrical MREs has become a common experimental approach for characterizing magneto-mechanical behavior due to its idealized geometry and accessible experimental setup. MRE compression experiments are generally conducted using a standard universal testing system (UTS) that is modified to permit the application of an external magnetic field during mechanical loading \cite{Koo2010, Danas2012, Janbaz2021, Qiao2020}. The external magnetic field is typically aligned with the compression axis to ensure a well-defined magneto-mechanical coupling direction. External magnetic fields are applied either by electromagnetic coils integrated with the UTS or by permanent magnet assemblies mounted above and below the specimen. These magnetic circuits generally have reported flux densities typically ranging from 10 mT to several hundred mT depending on the iron particle volume fraction of the specimens and experimental objectives \cite{Koo2010, Agirre2018, Kukla2020, Danas2012, Vatandoost2017, Janbaz2021, Qiao2020, Schubert2015, AbdulHamid2023}. Electromagnetic based setups offer the advantage of having continuously tunable and reversible magnetic fields while permanent magnet configurations provide a simpler alternative.  

MRE experimental setups are inherently complex because they require the simultaneous control, measurement, and interpretation of magnetic and mechanical domains. Each domain can influence the other in nonlinear and non-uniform ways. Unlike single constituent rubberlike specimens, the calculated macroscopic stress in MREs is not solely determined by the experimentally obtained bulk stretch or strain in the experiment.  Instead, like granular materials, fiber-reinforced polymers, and particle-filled elastomers, stress is assumed to be transmitted through discrete load paths inside the material \cite{Chen2023, Zhao2019, Johari2021, Feng2025}.  However, modeling an MRE adds another layer of complexity because magnetically induced forces between the magneto-sensitive particles can create and alter load paths.  For example, an externally applied magnetic field can generate body forces, torques, heating, and even microstructural rearrangements that will alter mechanical stiffness, deformation, and stress distribution \cite{Zhao2019}. Moreover, mechanical deformation affects the specimen’s response by altering attributes such as iron particle spacing and magnetic chain alignment.  

Experimental results indicate that neither the magnetic state nor the mechanical state can be treated as independent. Understanding and characterizing the particle interaction under mechanical and magnetic forces will advance MRE modeling.  The term "interaction" is chosen instead of "contact" to avoid confusion because contact in a macroscopic model implies two particles are rigidly touching like billiard balls. In an MRE, an interaction may represent multiple states such as direct particle-to-particle contact where iron particles are physically touching or nearly touching under magnetic attraction, bulk-mediated contact where nearby particles are interacting in a polymer whose local stress is altered by the magnetic attraction, and stick or slip interactions where the particle and matrix interfaces resist tangential motion due to the magnetic attraction \cite{Zhao2019}.  Once a magnetic field is applied in a magneto-mechanical experiment, mechanical load is no longer transmitted uniformly through the polymer but altered due to the magnetic particle interaction.  Furthermore, as the external magnetic field increases, new particle interactions can be activated and persist even if the magnetic field is later reduced or held constant, therefore introducing a memory-dependent nature to the MRE \cite{Zhao2019}.  The resulting set of interactions acts as a connected network of magnetic and mechanical constraints whereby stress travels through the material.

The most common strategy to characterize this complexity and coupling is to hold a subset of variables constant while deliberately changing others allowing the relationship between the experimental inputs and material response to become more observable, interpretable, and physically meaningful \cite{Koo2010, Agirre2018, Kukla2020, Danas2012, Vatandoost2017, Janbaz2021}.  To that end, the development of our equipment and methods was guided by the objective of targeting and isolating the inherent interdependent magneto-mechanical variables in the system. Without adaptable experimental platforms and carefully designed measurement protocols, many of the subtle but physically significant interactions between magnetic fields, deformation, and fixture induced forces may be obscured or misinterpreted as material behavior. Therefore, advancements in experimental hardware and methodology are as critical as advancements in constitutive theory, serving as the foundation upon which generalized models and simulations of MREs can be built.  


In this work, we present accessible and economical UTS modifications along with a robust method to capture and process magneto-mechanical data. Results obtained from compression tests with MRE cylinders under varying magnetic field strengths are presented to demonstrate the capabilities of our approach. Insight into spatial magneto-mechanical coupling and sensitivity to magnetic field inhomogeneity is obtained by comparing experiments under identical mechanical loading and constant magnetic field intensity while varying specimen position within the field. In addition, results from experiments performed with increasing magnetic field strength are compared to experiments with a constant magnetic field strength and identical mechanical loading.


\section{Magneto-mechanical stress}

The present work adopts the nonlinear magnetoelastic formulation developed by Dorfmann and Ogden \cite{Johari2021, Feng2025, Ogden1976, Ogden2004, Truesdell1965}. The Ogden stress equation is reformulated to be consistent with measured axial forces and an externally applied magnetic field as defined in equation (\ref{eq:Ogden2}),
\begin{equation}
\begin{aligned}
\prescript{}{}{\mathbf{t}}_{(33)} =
&\; 2 c_{1} \left( 1 - \frac{1}{\lambda^{3}} \right) \\
&+ 2 c_{2} \left[
    \left( \prescript{}{C}{I}_{1} - \lambda^{2} \right)
    - \left( \prescript{}{C}{I}_{1} - \frac{1}{\lambda} \right) \frac{1}{\lambda^{3}}
  \right] \\
&+ 2 c_{3} \lambda^{2} H^{2}
+ 2 c_{4} \lambda^{4} H^{2} ,
\end{aligned}
\label{eq:Ogden2}
\end{equation}

\noindent where $\lambda$ is stretch, $_CI_1$ is the first invariant of the Right Cauchy Green deformation tensor, $H$ is the externally applied magnetic field, and $c_n$ are the constitutive parameters. 

This approach ensures the constitutive expressions used in the analysis are directly compatible with the quantities measured during testing and are suitable for subsequent use in simulation.  The choice of $H$ as an independent variable is appropriate for the present experimental framework, as it is directly generated by the permanent magnets and can be independently controlled. In contrast, the magnetic flux density, $B$, and magnetization, $M$, depend on the material response, specimen geometry, and deformation state, which cannot be controlled independently during testing. Expressing the constitutive equations in terms of $H$ ensures a clear separation between externally applied magnetic loading and material response.

The constitutive equations for stress and magnetic flux density presented by Dorfmann and Ogden are originally expressed in the current or Eulerian configuration in terms of the Cauchy stress tensor. These equations are transformed into the reference or Lagrangian configuration, allowing the stress to be written in terms of the Second Piola Kirchhoff stress tensor, $\textbf{t}_{(33)}$.  Lagrangian formulations are generally used for solids because material identity and deformation history matter. Eulerian formulations are used for fluids because spatial fields matter and material tracking rapidly becomes impractical.  The assumption of homogeneous uniaxial compression and lateral traction free boundary conditions are imposed. Furthermore, the transverse components of the Second Piola Kirchhoff stress tensor are set equal to zero. Substituting this expression into the axial stress component yields the axial Second Piola Kirchhoff stress as a function of stretch and applied magnetic field. This expression forms the basis for the theoretical interpretation of the experimental results presented in this work.


\section{Materials and experimental setup}
\label{sec:section2:Materials}

\subsection{Introduction}
\label{sec:section2:Materials:Introduction}
The MRE specimens and experimental apparatus were designed to ensure repeatable, well controlled magneto-mechanical testing. Section \ref{sec:section2:Materials:Specimen} describes the fabrication of the isotropic silicone cylinder MREs by mixing carbonyl iron particles into a silicone matrix. Section \ref{sec:section2:Materials:ExSetup} describes the custom-built UTS which incorporates unique platen assemblies to facilitate variable magnetic field conditions during mechanical loading.

\begin{figure*}
    \centering
    \includegraphics[width=\linewidth]{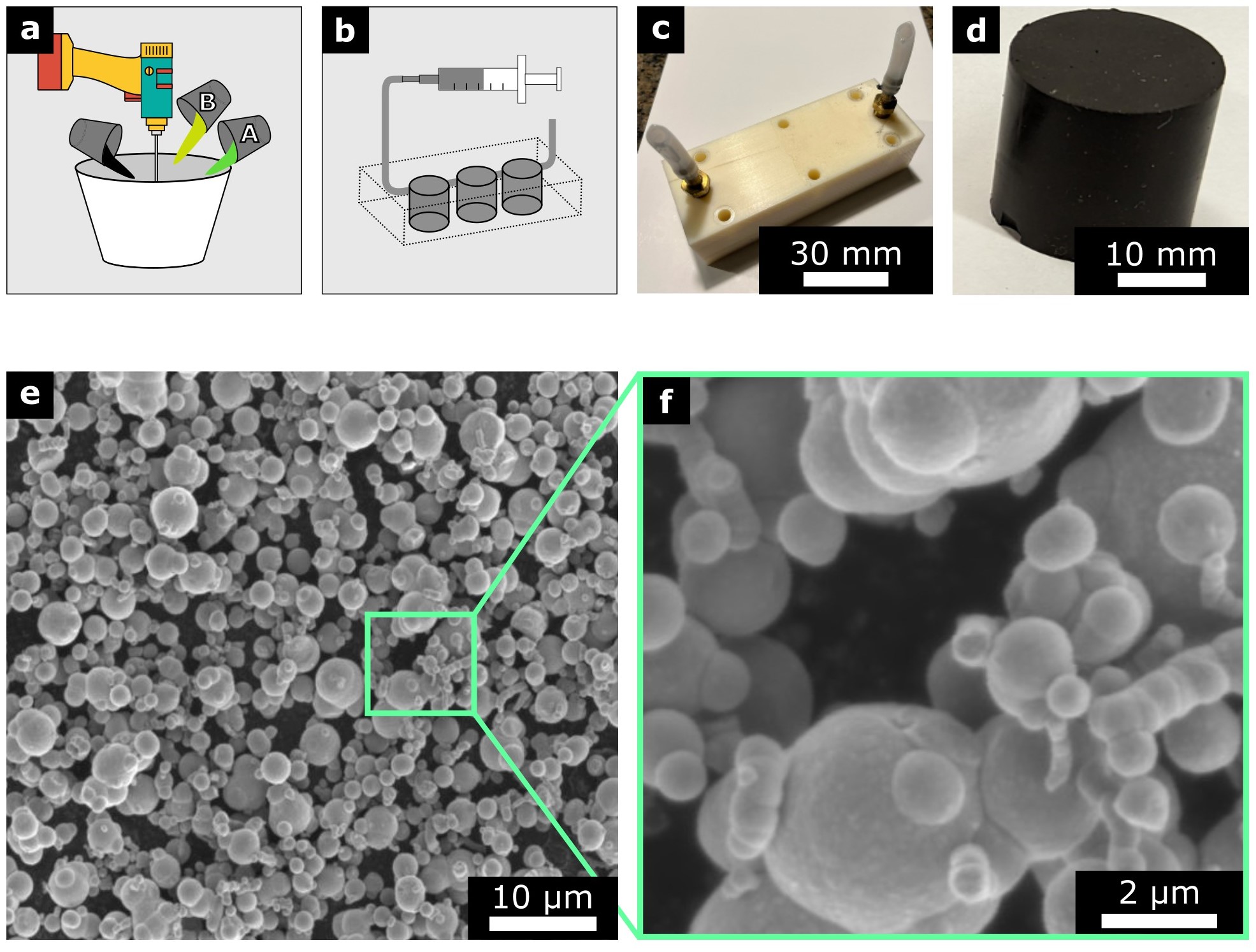}
    \caption{Preparation of MRE specimens. (a) Mixed utilizing an electric drill with mixing paddle. (b) The mixture is injected into the molds using an injection‑molding process. Diameter = 2.5 cm, Height = 2.5 cm. (c) Image of cylinder mold. (d) Image of cylinder sample. (e) Carbonyl iron particles (CIPs) under Scanning Electron Microscopy (SEM) at 5000x and (f) approximately 30000x magnification.}
    \label{fig_01}
\end{figure*}

\begin{figure*}
    \centering
    \includegraphics[width=0.9\linewidth]{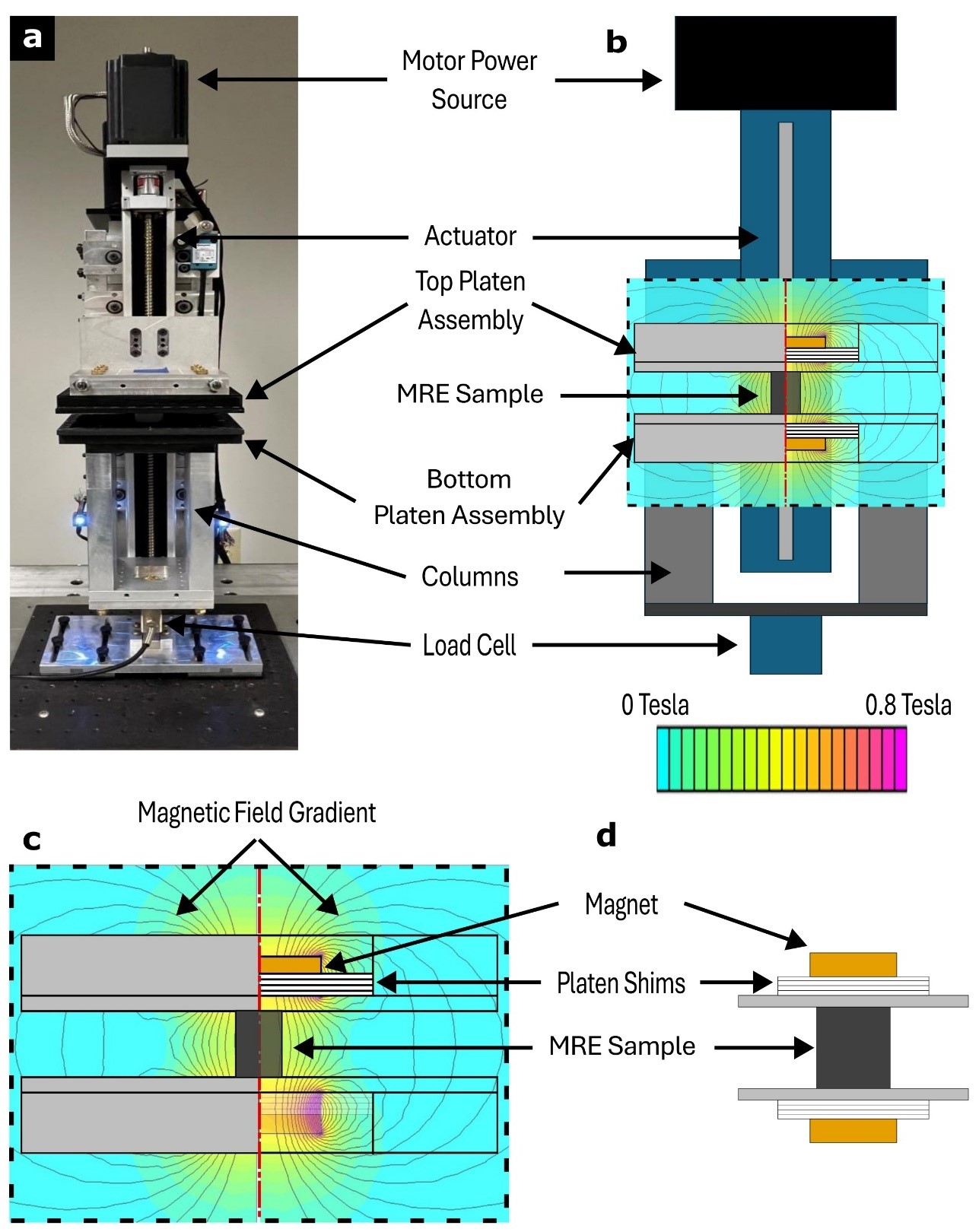}
    \caption{Description of custom universal testing system (UTS) and platen assembly (a) Photo of the UTS experimental setup for uniaxial compression. (b) Schematic of UTS experimental setup for uniaxial compression.  The platen assembly shown in the schematic has a transparent half section exposing the magnet and shims. (c) Inset of platen assembly from subfigure (b). (d) Schematic representing simplified platen assembly.}
    \label{fig_02}
\end{figure*}

\subsection{Specimen manufacturing}
\label{sec:section2:Materials:Specimen}

The isotropic silicone cylinders, seen in Fig. \ref{fig_01}d, are composed of spherical carbonyl iron particles (CIPs) (CIPMS, Chemical Store Inc.) with diameters ranging from 3 to 5 $\mu$m suspended in a bulk matrix of silicone (Ecoflex 00-20, Smooth-On Inc.). This silicone was selected because it has a pot life of at least 30 minutes, allowing time to thoroughly incorporate the iron particles. CIPs were chosen because they are magneto-sensitive with a negligible remanent magnetic field. Low remanence is essential because the MRE specimen must return to its initial magneto-mechanical state after the applied magnetic field is removed to ensure repeatable experiments.  

Fig. \ref{fig_01}(a-c) presents the key steps in the specimen manufacturing workflow.  The CIPs, silicone Part A, and silicone Part B were combined and mixed for 90 s with an electric mixer as shown in Fig. \ref{fig_01}a. The mixture was placed in a vacuum for 600 s to de-gas.  Next, the mixture was injected into the cylindrical molds of 25.4 mm diameter and 25.4 mm height as shown in Fig. \ref{fig_01}(a-b).  The specimens were cured in the molds for 24 h at room temperature without exposure to an external magnetic field to ensure isotropy.  Inhomogeneous or anisotropic mixtures may arise due to particle settling during curing, uneven particle distribution during mixing, or insufficient dispersion of the particles.  To validate that the particles were uniformly distributed and adequately dispersed, multiple Vibrating Sample Magnetometer (VSM) (PPMS DyanCool, Quantum Design PPMS DynaCool) experiments were conducted. These experiments verified that the magnetic moment, which is proportional to the mass of iron, was equivalent across different regions of the specimen.  Two cylindrical specimen sets with iron particle concentrations of 0\% vol and 7.35\% vol (35\% by mass), were manufactured (n=4). It is important to note that all samples were poured from the same silicone batch to ensure that the specimens without CIPs truly represented a “bulk only” mechanical response.

\subsection{Experimental setup}
\label{sec:section2:Materials:ExSetup}
For this study, the UTS, shown in Fig. \ref{fig_02}(a-c), is comprised of a custom-designed modular aluminum frame, a linear actuator (NBC-BG3305A-600H/AE2, Anaheim Automation), an STL-T8707 load cell (AMCells Corp.), and two adjustable compression platen assemblies. The actuator provides a maximum travel distance of 600 mm. The load cell has a rated capacity of 113.4 kg. and was calibrated using certified reference weights (American Weigh Scales). Four aluminum columns (203.2 mm in length) separate the upper surface of the load cell from the lower compression platen to minimize magnetic interference between the load cell and the UTS magnets. Non ferromagnetic brass and plastic hardware were used throughout the UTS assembly to further reduce magnetic noise. System validation was performed using a commercial UTS (TA.XTplusC Texture Analyzer, Stable Micro Systems) through a series of experiments utilizing specimens of varying geometry, loading modes, and loading rates.  

Each platen assembly consists of an outer platen shell, a set of platen shims, and a cylindrical neodymium magnet. The platens are manufactured from polylactic acid (PLA) using a 3D printer (Creator Pro 2, Flashforge). An internal cavity in each platen assembly accommodates one or more neodymium magnet(s) along with multiple shims. Each cylindrical neodymium magnet (DX88, K\&J Magnetics) has a diameter of 38.1 mm and a height of 12.7 mm with a magnetic grade of N42. The plastic shims (9303K34, McMaster Carr) have a thickness of 0.635 mm. The number of shims in the upper and lower platen assemblies can be adjusted to alter the distance between the encased permanent magnets and the strength of the magnetic field. 


\section{Experimental procedures}
\label{sec:section2:ExProcedures}

\subsection{Introduction}
\label{sec:section2:ExProcedures:Introduction}

Prior to mechanical testing of the MRE specimens, ancillary experiments were performed to establish the applied magnetic field intensity and quantify the magnet-to-magnet pull-force. Section \ref{sec:section2:ExProcedures:MagFieldCal} describes the experimental characterization of the applied magnetic field used in subsequent analyses produced by the permanent magnet in the platen assemblies.  Section \ref{sec:section2:ExProcedures:PullForce} details the measurement and removal of magnet-to-magnet pull-forces to enable correction of the load cell signal during compression testing.  Section \ref{sec:section2:ExProcedures:Compression}  presents the mechanical conditioning protocol and uniaxial compression testing procedure used to measure the coupled magneto-mechanical response of the MRE specimens.

\subsection{Magnetic field calibration}
\label{sec:section2:ExProcedures:MagFieldCal}

The magnetic B-field generated between the permanent magnets embedded in the platen assemblies was characterized in the absence of a specimen. This procedure was performed to estimate the externally applied magnetic field, $H$, which is used as one of the independent variables in subsequent constitutive analyses \cite{Ogden1976, Truesdell1965, Heaviside1893, Eringen1980, Eringen1975EM}.  With the lower platen in a fixed position, the upper platen was positioned at a series of prescribed separation distances. At each platen separation, the actuator was held fixed while the magnetic flux density in the air gap between the platens was measured using a Hall-effect gaussmeter (Model 5100 Series, F.W. Bell).  Measurements were obtained at multiple locations between the platen assemblies, including the geometric center of the magnetic field.  
Because air exhibits negligible magnetization, the measured magnetic flux density corresponds directly to the magnetic field produced by the permanent magnets alone. The applied magnetic field intensity, $H_{Applied}$ was calculated from the measured magnetic flux density in air, $B_{Air}$, according to equation (\ref{eq:2_2}), where $\mu_0$ is the permeability of free space.
\begin{alignat}{3}
    B_{Air} = \mu_0 H_{Applied}
    \label{eq:2_2}
\end{alignat}
The discrete field measurements collected at each platen separation were used for two purposes. First, they served to validate a magnetostatic model developed using Finite Element Method Magnetics (FEMM) simulation software, ensuring consistency between experimental measurements and numerical predictions of the magnetic field distribution. Second, the measured geometric center data was interpolated to generate a continuous relationship between applied magnetic field intensity and the distance between the permanent magnets. This relationship was subsequently used to estimate the applied magnetic field corresponding to any given platen separation distance during mechanical testing with MRE specimens.

\subsection{Experimental pull-force}
\label{sec:section2:ExProcedures:PullForce}

The \textit{magnet-to-magnet pull-force} is defined as the contribution to the load cell signal arising from magnetic interactions between the permanent magnets and, when present, the MRE specimen. This pull-force consists of two components.  First, the \textit{baseline pull-force}, which corresponds to the direct magnetic attraction between the permanent magnets in the absence of a specimen.  Second, the \textit{material-induced pull-force distortion}, which arises from the interaction of the magnetic field with the MRE. The total pull-force is expressed as the sum of the baseline pull-force and the material-induced pull-force distortion. As the platen separation distance decreases during compression, the magnets move closer together.  Distance between the magnets alters the magnet-to-magnet attraction along the loading axis, changing the measured load cell signal. 


To isolate the mechanical stress response of the specimen, this magnetic contribution must be removed from the total measured force. Baseline pull-forces were estimated by two independent procedures. In the first procedure, compression tests were performed without a specimen placed between the platens, allowing the magnet-to-magnet attraction to be characterized independently as a function of platen separation distance. In the second procedure, two sets of compression experiments were conducted using specimens containing no magneto-sensitive material (0\% iron concentration). These specimens underwent 40\% compressive strain both with and without permanent magnets installed in the platen assemblies. The difference between the measured force responses of the unfilled silicone obtained with and without magnets provides an estimate of the baseline pull-force.

When an MRE specimen is introduced between the platens, the pull-force is modified by the magnetization of the embedded iron particles. Under an applied magnetic field, these particles develop induced magnetic moments and interact to form field-aligned microstructures, effectively increasing the magnetic permeability of the gap between the platens. This permeability enhancement strengthens the magnetic attraction between the permanent magnets, producing an additional contribution to the pull-force. Furthermore, mechanical compression of the specimen alters particle spacing, orientation, and local magnetic interactions, leading to changes in the internal magnetic field distribution. These magneto-mechanical effects are associated with magnetoelastic interactions, whereby deformation modifies the magnetic state of the material and contributes magnetic stresses to the measured force. Consequently, the magnitude of the material-induced pull-force distortion depends on the applied magnetic field strength, the concentration of iron particles, and their spatial distribution.   A minimum material-induced pull-force distortion was estimated by first measuring the load cell signal while the MRE was between the platens and not contacting the upper platen.  With this measurement, the change percentage of the baseline pull-force was calculated.  This percentage multiplied by the original baseline pull-force represents the estimated minimum material-induced pull-force distortion.

\subsection{Experimental protocol}
\label{sec:section2:ExProcedures:Compression}

Prior to testing, each specimen was mechanically conditioned to minimize Mullins effects \cite{Mullins1969, EliasZuniga2020}. Compression experiments were conducted on cylindrical MREs with a diameter of 25.4 mm and a height of 25.4 mm. Specimens were prepared with volumetric CIP concentrations of 0\% and 7.35\% (35\% by mass). All tests were performed at sufficiently low speeds such that inertial and rate-dependent effects could be neglected.  Prior to each experiment, the load cell was tared with the top platen assembly positioned 100 mm above the reference configuration. This procedure ensured an initial zero-load condition and prevented magnet-to-magnet interactions from being registered by the load cell. The top platen assembly was then lowered to establish the reference configuration, defined as the point of initial contact with the specimen.  Each specimen underwent 40\% compressive strain at a strain rate of 0.019s$^{-1}$, corresponding to an actuator speed of 0.5 mm/s, and the deformation was held for 90 s. Following the hold period, the top platen assembly was returned to its initial position.  During testing, raw voltage signals and actuator position data were recorded and converted to force (N) and displacement (mm) respectively. The estimated pull-force arising from magnetic interactions was subtracted from the force measurements using data obtained from corresponding ancillary experiments described previously.

\section{Methods of analysis}
\label{sec:section2:MoA}

\begin{figure*}
    \centering
    \includegraphics[width=0.7\linewidth]{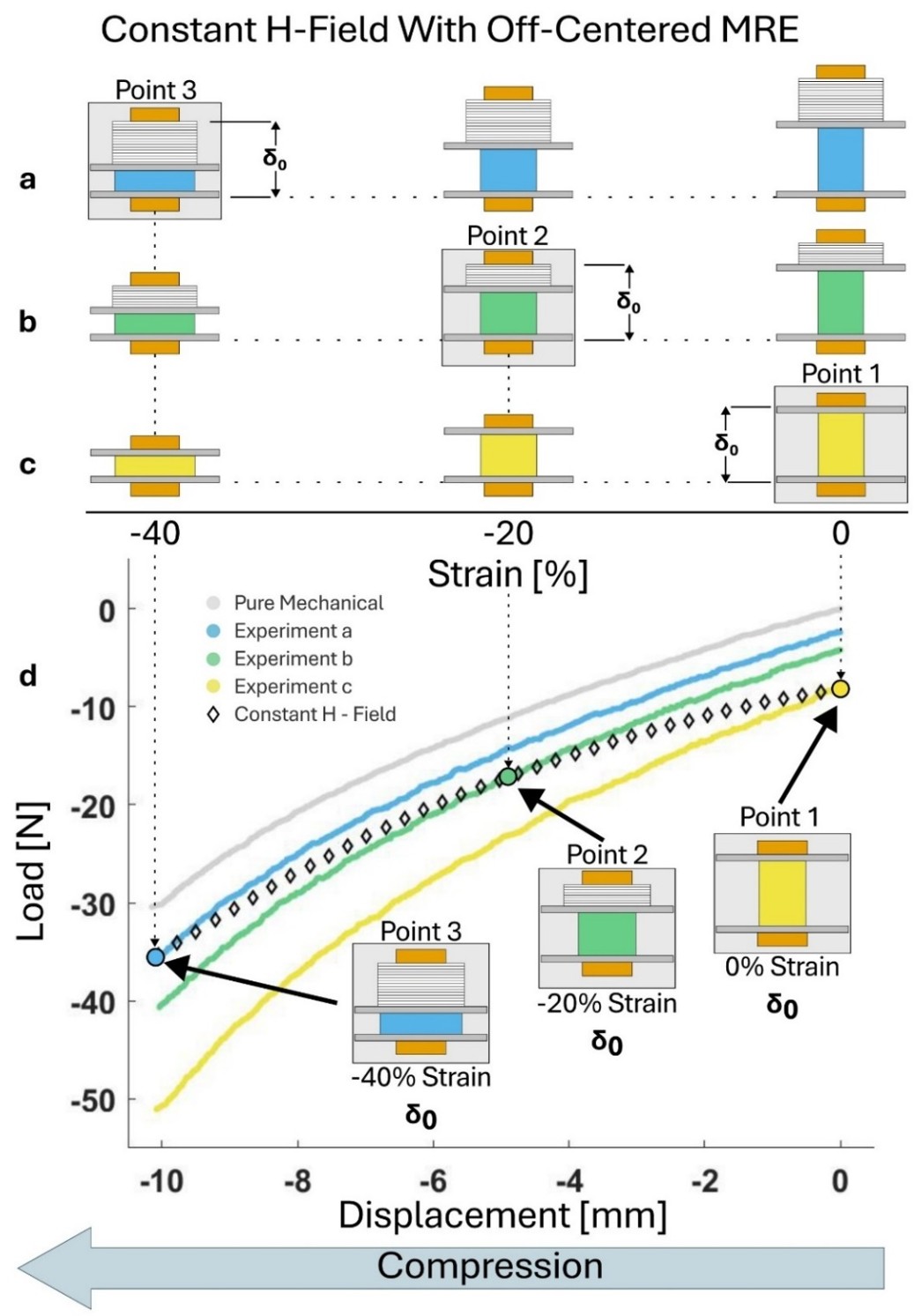}
    \caption{Schematic establishing scenario 1. (a) Experiment a: Uniaxial compression with 16 shims on top platen and 0 shims on bottom platen. The shaded schematic with specimen color blue corresponds to point 3 in subfigure (d). (b) Experiment b: Uniaxial compression with 8 shims on top platen and 0 shims on bottom platen. Shaded schematic with specimen color green corresponds to point 2 in subfigure (d). (c) Experiment c: Uniaxial compression with 0 shims on top platen and 0 shims on bottom platen. Shaded schematic with specimen color yellow corresponds to point 1 in subfigure (d). (d) Load-displacement curves for experiment a, experiment b, experiment c, and the experiment with no magnets on the UTS machine. Points 1, 2, and 3 are connected by a black line representing the interpolated constant applied H-field Load Displacement curve.}
    \label{fig_03}
\end{figure*}

Load displacement data from a series of compression experiments with 7.35\% vol (35\% by mass) iron-filled MRE specimens was post-processed to remove the effects of pull-force. In each experiment, the number of shims inserted into the top and bottom platen assemblies was deliberately varied to adjust the initial vertical separation between the permanent magnets. As the platens were brought together during compression, the magnet separation decreased.  Therefore, at any point along the measured load displacement curve, the magnet spacing is determined by three known quantities: (i) platen and shim thickness, (ii) the number of shims used in the experiment, and (iii) the measured platen displacement. Because these geometric factors are known a priori, the magnet-to-magnet distance at any point in the experiment can be computed using simple arithmetic.  For each experiment, a single data point is extracted at the exact displacement at which the magnets reach a target separation distance. When this procedure is repeated across a set of experiments with different shim configurations, the resulting collection of extracted points has the same magnet-to-magnet distance.  In other words, each point represents a different mechanical compression in the same effective applied magnetic field. This process is illustrated schematically in Fig. \ref{fig_03}. By sorting these extracted points by displacement, one obtains a discrete set of measurements representing the same mechanical loading under an estimated constant magnetic field condition. Interpolating this discrete set yields a continuous approximation of the load displacement curve, which represents the specimen tested with the magnets held at that constant separation distance throughout the entire experiment. This strategy offers a practical means of generating \textit{field-dependent magneto-mechanical response curves without performing dedicated constant magnetic field experiments}. In effect, a dataset representing the effective constant field behavior of the MRE can be constructed through post-processing and using only a sequence of straightforward compression tests with strategically varied shim configurations.

\begin{figure*}
    \centering
    \includegraphics[width=0.7\linewidth]{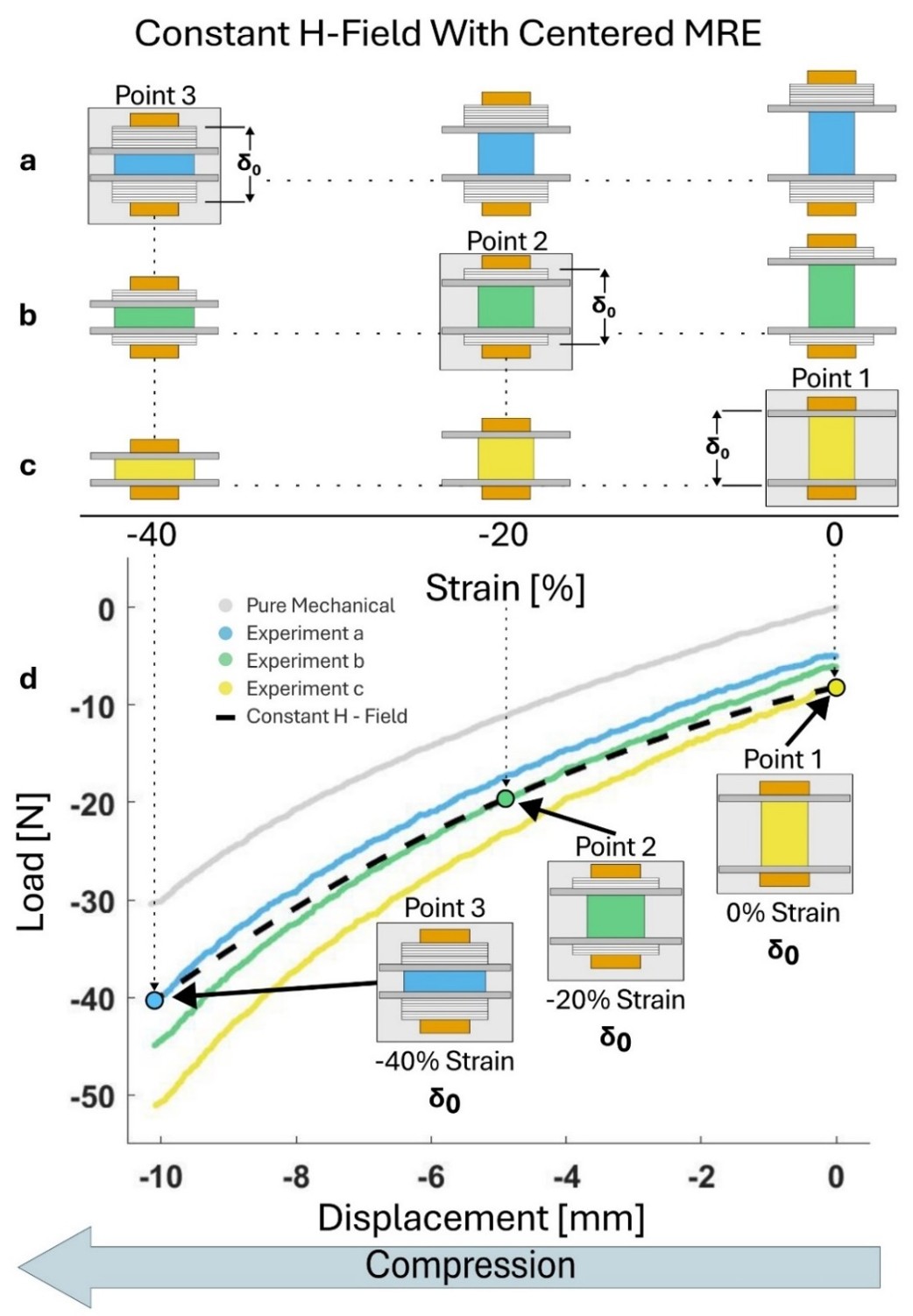}
    \caption{Schematic establishing scenario 2. (a) Experiment a: Uniaxial compression with 8 shims on top platen and 8 shims on bottom platen. The shaded schematic with specimen color blue corresponds to point 3 in subfigure (d). (b) Experiment b: Uniaxial compression with 4 shims on top platen and 4 shims on bottom platen. Shaded schematic with specimen color green corresponds to point 2 in subfigure (d). (c) Experiment c: Uniaxial compression with 0 shims on top platen and 0 shims on bottom platen. Shaded schematic with specimen color yellow corresponds to point 1 in subfigure (d). (d) Load Displacement curves for experiment a, experiment b, experiment c, and the experiment with no magnets on the UTS machine. Points 1, 2, and 3 are connected by a black line representing the interpolated constant applied H-field Load Displacement curve.}
    \label{fig_04}
\end{figure*}

To clarify the method and illustrate its usefulness for experimentalists seeking to characterize MREs, three simplified example scenarios are illustrated in Fig. \ref{fig_03} and Fig. \ref{fig_04}.  Fig. \ref{fig_03}(a-c) and Fig. \ref{fig_04}(a-c) each form a 3x3 array. Each row in these arrays denotes a single compression experiment.  The columns of the arrays represent 0\%, 20\%, and 40\% compressive train (ordered from right to left).  
The first scenario represents mechanical compression from 0\% to 40\% compressive strain with a constant applied magnetic field and an MRE specimen off-centered relative to this applied magnetic field.   This scenario is composed of the three data points matching the diagonal of the 3x3 array illustrated in Fig. \ref{fig_03}(a-c).  These points are labeled Point 1, Point 2 and Point 3 and are highlighted in gray. These shaded diagonal elements, shown in Fig. \ref{fig_03}(a-c), highlight the compressions where the magnet separation distance of $\delta_0 = 30$  mm is identical despite differing levels of mechanical compression, illustrating the basis of the data extraction and estimation.  The blue specimen in Fig. \ref{fig_03}a is subjected to uniaxial compression with sixteen (16) shims in the top platen assembly and zero shims in the bottom platen assembly. Fig. \ref{fig_03}b uses eight (8) shims in the top platen assembly and zero shims in the bottom platen assembly. Fig. \ref{fig_03}c uses no shims.  

In Fig. \ref{fig_03}d, five load-displacement data curves are shown. Three of these data curves map directly from the experiments in Fig. \ref{fig_03}(a-c) and provide a single extracted data point used to construct scenario one.  These three points are interpolated to generate the scenario one load displacement estimation shown as the black diamond curve in Fig. \ref{fig_03}d.  This diamond black data curve is the simulated load--displacement response under a constant magnetic field with the MRE specimen off-centered in the magnetic field.  Finally, the gray curve in Fig. \ref{fig_03}d serves as a baseline, representing mechanical load versus displacement of the specimen without magnets installed on the UTS.


The second scenario, shown in Fig. \ref{fig_04}, is presented in the same format as Fig. \ref{fig_03}.  The difference in the three experiments represented in Fig. \ref{fig_04}(a-c) versus Fig. \ref{fig_03}(a-c) is the configuration of the shims in the platen assemblies. The mechanical compression in all experiments is identical. Similarly, the distance between the magnets, $\delta_0$, is approximately the same across the two scenarios, guaranteeing a constant applied magnetic field during the compression.  The subtle difference between scenario one, Fig. \ref{fig_03}, and scenario two, Fig. \ref{fig_04}, is the position of the specimen relative to the vertical center of the externally applied magnetic field. In scenario one, Fig. \ref{fig_03}, because of unequal number of shims in the top and bottom platen assemblies, the specimen becomes increasingly off-centered as the specimen is compressed.  In scenario two, Fig. \ref{fig_04}, an equal number of shims in the top and bottom platen assemblies ensures the specimen remains centered as it is compressed.  Row a (blue) in Fig. \ref{fig_04} uses eight (8) shims in both the top and bottom assemblies.  Row b (green) in Fig. \ref{fig_04} uses four (4) shims in both the top and bottom assemblies.  Row c (yellow) in Fig. \ref{fig_04}, which is the same as row c (yellow) in Fig. \ref{fig_03} uses no shims.  

The third scenario, shown in both Fig. \ref{fig_03}c and Fig. \ref{fig_04}c  as the yellow load displacement curve, represents the same mechanical loading as scenarios one and two but with an increasing magnetic field instead of a constant magnetic field.  This reference configuration in the third scenario also serves as the reference configuration for both scenario one and scenario two.  Because all three scenarios share identical mechanical compression histories, the differences in the load responses can be attributed directly to magnetic effects.

Load displacement data from compression tests on MRE specimens were post-processed to remove magnetic pull-forces and simulate constant field responses. Magnet spacing during each experiment was calculated from known platen geometry, shim configurations, and measured displacement. For a chosen target magnet separation, a single data point was extracted from each experiment at the displacement where that separation occurred. Repeating this process across experiments with different shim stacks produced sets of data points with identical applied constant magnetic fields and differing mechanical loading. Sorting and interpolating these points yielded load displacement curves representing constant field behavior without requiring dedicated constant field tests. Fig. \ref{fig_03} and Fig. \ref{fig_04}  illustrate this method for three scenarios: constant magnetic field with an off-centered specimen, constant magnetic field with a centered specimen, and increasing magnetic field during compression. 


\section{Results and discussion}
\label{sec:section2:Results}

\begin{figure*}
    \centering
    \includegraphics[width=0.7\linewidth]{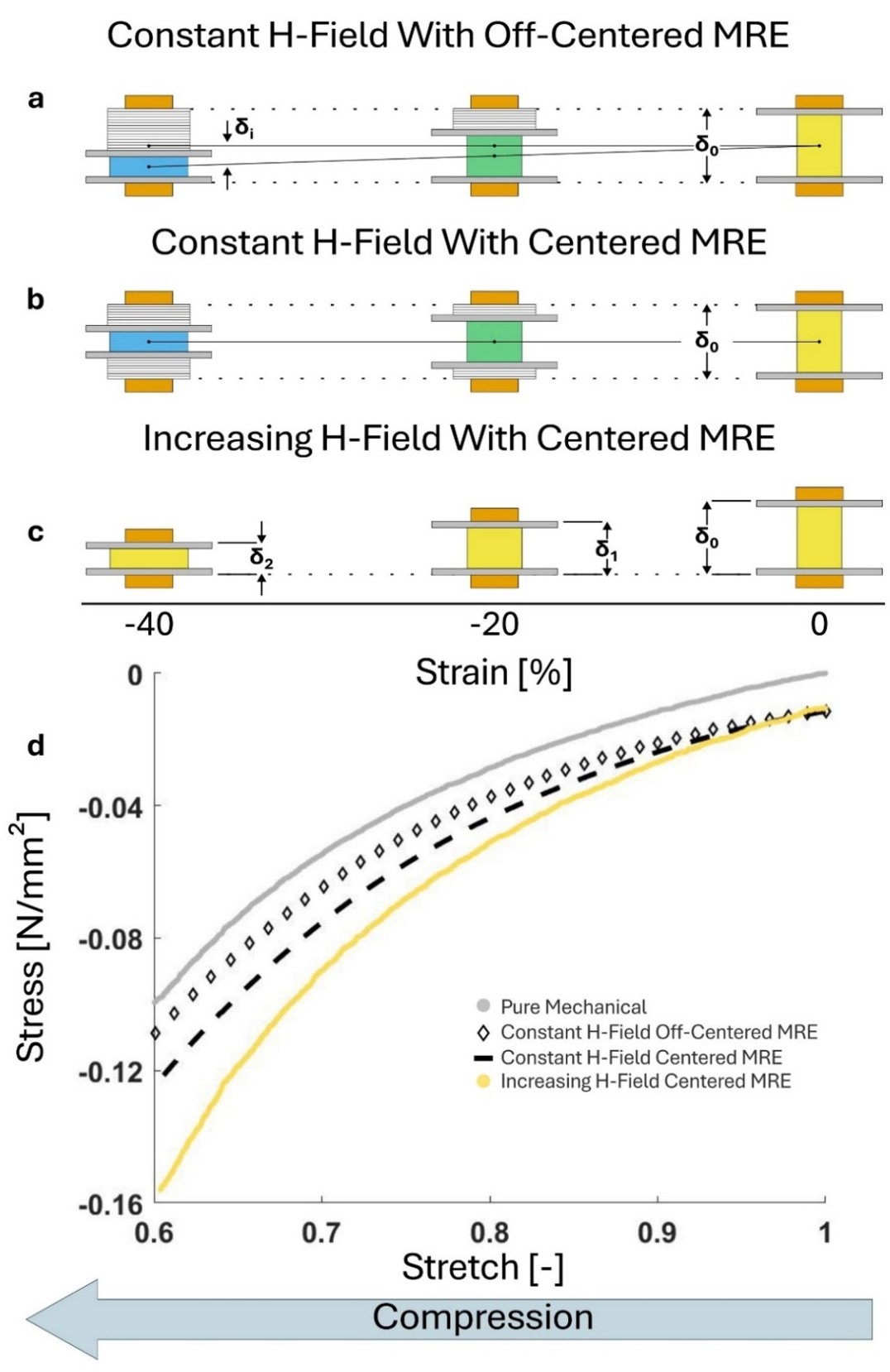}
    \caption{Comparison of scenarios 1, 2, and 3. (a) Experiment a: Uniaxial compression representing the diagonal components of Fig. \ref{fig_03}(a-c). This panel illustrates the diverging geometric center of the specimen and the magnetic field. The distance between magnets is constant. The specimen is off-centered closer to the bottom magnet. (b) Experiment b: Uniaxial compression representing the diagonal components of Fig. \ref{fig_04}(a-c). This panel illustrates the equal geometric center of the specimen and the magnetic field.}
    \label{fig_05}
\end{figure*}

Two simulated constant magnetic field MRE compression data curves were generated by extracting specific data points from compression experiments with varied shim configurations. These two scenarios and data from an increasing magnetic field compression experiment are compared to highlight how subtle experimental setup changes cause significant stress variations. Fig. \ref{fig_05}(a-c) presents schematics representing compression (ordered from right to left), the geometric center of the applied magnetic field, the distance between magnets, and the MREs’ geometric center and corresponding location relative to the center of the magnetic field.  Fig. \ref{fig_05}d displays the stress stretch curves for a single MRE specimen across the three magneto-mechanical compression scenarios, along with the pure mechanical experimental data curve.

The three scenarios, shown in Fig. \ref{fig_05}, illustrate the load sensitivity to multiple applied magnetic fields.  Scenario one, Fig. \ref{fig_05}a, has a constant non-uniform field with a vertically off-centered MRE specimen.  Scenario two, Fig.~\ref{fig_05}b, has a constant non-uniform field with a centered MRE specimen. Scenario three, Fig. \ref{fig_05}c, has an increasing magnetic field during compression due to decreasing magnet spacing.   These scenarios are not redundant.  They are complementary datasets representing distinct aspects of the magneto-mechanical response and are necessary to derive a more general model of the MRE. Scenario two (constant non-uniform field, centered specimen) provides the closest approximation to a baseline constitutive test with a fixed magnetic state. The specimen was kept in the center region of the magnetic field throughout the deformation. Scenario three (magnets move closer, field increases) is essential because the applied magnetic field is no longer constant but becomes a function of displacement. This is representative of how MRE components behave in practical devices, where deformation often changes a magnetic gap. It exposes whether the model can predict realistic behavior in systems where geometry changes will induce field changes. Scenario one (constant non-uniform field, off-centered specimen) is important because it probes sensitivity to spatial field gradients.  This scenario is unavoidable in real magnetic circuits and is often overlooked in simplified constitutive identification \cite{Koo2010, Schubert2015}. When the specimen is placed closer to one magnet, it experiences a stronger magnetic field and steeper field gradients. The MR effect increases nonlinearly with magnetic field strength; therefore, even a relatively small shift in position within the field can lead to a noticeable change in stiffness. 
Fig. \ref{fig_05}d presents stress stretch curves obtained from four uniaxial compression data curves with the same MRE specimen under identical mechanical loading conditions. In all data curves, the specimen underwent 40\% compressive strain (approximately 10 mm displacement) at an identical strain rate. The gray curve represents a purely mechanical reference test conducted without magnets, resulting in an initial load of 0 N/mm$^2$ and a final load of approximately -0.10 N/mm$^2$ at 40\% compressive strain. The remaining three curves represent scenarios conducted with permanent magnets embedded in both the upper and lower platens and therefore include magneto-mechanical effects. In all three magnetic scenarios, the stress stretch curves originate at approximately -0.02 N/mm$^2$ due to the presence of magnetic interactions at the reference configuration. Scenario one, shown with black diamonds, corresponds to a constant magnetic field configuration in which the magnet spacing is constant throughout compression, and the specimen is off-center, closer to the bottom magnet.  This scenario reaches a stress of approximately -0.11 N/mm$^2$ at 40\% compression. Scenario two, shown with black dashes, also maintains a constant magnet spacing but with the specimen centered between the two magnets, resulting in a higher measured stress of approximately -0.12 N/mm$^2$ at 40\% compression. Scenario three, shown in yellow, represents a centered specimen subjected to an increasing magnetic field, where the magnets move closer together during compression, producing the highest stress of approximately -0.16 N/mm$^2$ at 40\% compression. 

When compared to the purely mechanical reference response shown by the gray curve, the influence of magneto-mechanical effects in the remaining three scenarios is significant. At 40\% compression, scenario one exhibits an approximately 10\% increase in stress relative to the mechanical baseline, while scenario two shows an increase of approximately 20\%, demonstrating that specimen position within an otherwise identical constant magnetic field can significantly alter the measured response.  Using the centered configuration (scenario two) as an idealized reference, a vertical offset of only $\delta_c = 5$ mm in the specimen position results in an approximate 10\% reduction in stress at 40\% compression. The yellow curve, corresponding to a centered specimen subjected to a continuously increasing magnetic field as the magnets approach during compression, exhibits an approximately 60\% increase in stress relative to the mechanical reference, consistent with enhanced magneto-mechanical coupling under increasing field strength. These results illustrate that magneto-mechanical stiffening, magnetic field evolution, and specimen positioning cannot be resolved using a single experimental configuration. Experimental techniques such as those presented here are necessary to expose these consequential differences and to generate datasets suitable for developing more general constitutive models of MREs rather than models calibrated to a single, idealized test condition.


\begin{table*}
\centering
\caption{Constitutive parameters $C_1$ to $C_4$ obtained from independent calibration of the Dorfmann-Ogden nonlinear magnetoelastic formulation, equation (\ref{eq:Ogden2}), using four datasets for the same MRE cylindrical specimen subjected to 40\% compressive strain under varying magnetic field conditions. The first row corresponds to purely mechanical loading with no applied magnetic field. The second and third rows correspond to constant magnetic field conditions with identical initial magnet spacing (matching the reference configuration of the increasing-field case in row 4), with the specimen intentionally off-centered by 5 mm along the compression axis and centered along the compression axis, respectively. The fourth row represents compression with an increasing magnetic field arising from platen-mounted magnets. The mechanical parameters $C_1$ and $C_2$ are identical across all cases, reflecting the common specimen and loading path. In contrast, the magneto-mechanical coupling parameters $C_3$ and $C_4$ vary between datasets; notably, the differences between the centered and off-centered configurations under constant field highlight the sensitivity of the calibrated response to small positional changes. \\}

\begin{tabular}{@{}lrrrr@{}}
\toprule
& $C_1$   & $C_2$   & $C_3$ &$C_4$ \\ \midrule
Pure Mechanical & $2.83e^{-2}$ & $7.22e^{-3}$ & 0.00     & 0.00     \\
Constant Magnetic Field   Off-Centered Specimen & $2.83e^{-2}$ & $7.22e^{-3}$ & $-3.09e^{-2}$ & $2.00e^{-2}$ \\
Constant Magnetic Field   Centered Specimen     & $2.83e^{-2}$ & $7.22e^{-3}$ & $-7.99e^{-2}$ & $7.37e^{-2}$ \\
Increasing Magnetic Field                       & $2.83e^{-2}$ & $7.22e^{-3}$ & $-1.04e^{-2}$ & $9.58e^{-2}$ \\ \bottomrule
\end{tabular}
\label{table:2_1}
\end{table*}

The nonlinear magnetoelastic formulation of Dorfmann and Ogden, equation (\ref{eq:Ogden2}), was calibrated independently against three distinct scenarios represented in Fig. \ref{fig_05}d  and summarized in Table \ref{table:2_1} \cite{Ogden1976}. In the first scenario, a constant externally applied magnetic field was imposed while the specimen was intentionally off-centered during compression, introducing asymmetric magneto-mechanical interaction. In the second scenario, the magnetic field remained constant, but the specimen was centered during compression, resulting in a nominally symmetric loading configuration. In the third scenario, the specimen was centered and compressed while the externally applied magnetic field increased concurrently with deformation. Although the mechanical compression was identical in all cases, calibration of the constitutive model shows that the nonlinear magneto-mechanical coupling parameters $C_3$ and $C_4$ differ appreciably across the three scenarios. Even the small 5 mm positional offset between the two constant-field configurations produces measurable changes in these parameters, indicating strong sensitivity of the inferred constitutive response to spatial field distribution. This outcome demonstrates that characterization of MRE behavior cannot rely on a single testing configuration; rather, distinct yet realistic operating conditions activate different aspects of the nonlinear response. These results underscore the necessity of multi-experiment calibration to robustly parameterize nonlinear MRE constitutive models for predictive simulation and design.

Accurate modeling of MREs requires experimental data from multiple magneto-mechanical loading scenarios because the measured load response is not a direct measurement of “material stiffness” alone. The load cell signal reflects a multi-physics system in which the polymeric matrix contributes nonlinear viscoelastic stresses, the magneto-sensitive particles contribute magnetic field dependent interactions, and the external magnetic circuit (permanent magnets, platen assemblies, air gaps, and specimen position) contributes additional forces.   In an MRE compression test using magnetized platens, the measured load may be viewed as a superposition of three contributing factors. First, a purely mechanical contribution governed by the matrix rheology.  Second, a field-dependent stiffening contribution from particle interactions.  Finally, a magnetic circuit contribution associated with magnet-to-magnet attraction modified by the specimen’s permeability and local field distribution. Even when experiments are carefully designed, these contributions are not linearly separable.  Mechanical deformation alters the specimen geometry, which modifies the internal magnetic field.  This altered magnetic field changes particle magnetization and the MR effect, changing the effective permeability perceived by the magnetic circuit and the magnet-to-magnet attraction. Future models intended for predictive simulation should attempt to account for these strongly coupled interactions. When only a single loading scenario is used, parameter identification becomes nearly impossible.  Consequently, multiple, distinct loading and magnetic field configurations are required to provide independent constraints and enable identification of model parameters. The experimental equipment and methodology presented here are designed to create complementary loading scenarios and thereby enable more accurate characterization of MRE behavior.  These configurations will manifest as an increase or decrease in stiffness that is not attributable to changes in material properties but rather to position dependent magnetomechanical coupling within a non uniform magnetic field.


\section{Conclusion}
\label{sec:section2:Conclusion}

This work presents a practical and adaptable experimental methodology to assist in characterizing the magneto-mechanical compression of MREs using a modified UTS with integrated permanent magnet platens. By exploiting variations in magnet spacing and specimen position, this approach enables the collection of complementary datasets that capture constant field and spatial field inhomogeneity effects under identical mechanical loading conditions. These datasets reveal that the measured load response of MREs is strongly influenced not only by material stiffening but also by magnetic circuit interactions and magnetic field gradients. Together, the experimental methods and analysis presented here provide a pathway toward more robust data.  Therefore, advancing reliable parameter identification and validation of magnetoelastic models. The approach supports the development of predictive simulations capable of accounting for realistic magnetic environments, geometric changes, and alignment variations encountered in practical MRE applications.

\section*{Acknowledgements}

The authors extend their appreciation to Purdue University for providing the necessary space for this work. The authors gratefully acknowledge Dr. Neil Dilley for assisting with the magnetic measurements utilizing the PPMS Dynacool VSM.

\section*{Author contributions}

Paul M. Mitalski contributed to conceptualization, data curation, formal analysis, funding acquisition, investigation, methodology, project administration, resources, software, supervision, validation, and writing – original draft. Aiken L. Komensen contributed to data curation, formal analysis, methodology, investigation, visualization, validation, and writing – review and editing. Dimitar K. Vasilev contributed to data curation, investigation, visualization, validation, and writing – review and editing. Jacob C. McGough contributed to conceptualization, data curation, formal analysis, funding acquisition, investigation, methodology, resources, software, supervision, validation, and writing – review and editing. Guang Lin contributed to resources and writing – review and editing. John A. Howarter contributed to resources, validation, and writing – review and editing. John H. Cushman contributed to supervision, validation, and writing – review and editing. Chelsea S. Davis contributed to supervision, visualization, and writing – review and editing.

\section*{Funding}

This research was supported by Conatus LLC, Indiana, United States of America. 

\section*{Data availability}

The datasets generated during and/or analysed during the current study are available from the corresponding author on reasonable request.

\section*{Statements and Declarations}

\subsection*{Competing Interests}
Paul M. Mitalski is the founder and CEO of Contatus LLC.


\bibliography{references}

\end{document}